\documentclass[showpacs,aps,amsmath,letterpaper,nofootinbib,reprint,showkeys,superscriptaddress,longbibliography,prl]{revtex4-2}
\usepackage{dcolumn}    
\usepackage{bm}         
\usepackage{ifpdf}
\usepackage{amssymb,lineno,amsfonts}
\usepackage{graphicx}   
\usepackage{bbm}
\usepackage{mathrsfs}
\usepackage{mathtools}
\usepackage{upgreek}

\usepackage{epstopdf}
\usepackage{setspace}
\usepackage{hyperref}
\usepackage{cleveref}
\usepackage{bbold}
\usepackage[matrix,frame,arrow]{xypic}
\usepackage{float}
\usepackage{soul}
\usepackage{tikz}
\usepackage{natbib}
\usepackage{color} 
\usepackage{subfigure}
\usepackage{bbold}
\usepackage{tikz}
\usepackage{amsthm}
\usepackage{academicons}
\usepackage[english]{babel}

\definecolor{med-blue}{RGB}{25,25,112} 
\hypersetup{colorlinks, linkcolor={blue},citecolor={blue}, urlcolor={blue}}

\usepackage{orcidlink}

\begin{document}
\title{
Multiple Quantum Coherences as Entangled Time Crystals for AC-field Sensing 
}
\author{C Alexander}
\email{conan.alexander@students.iiserpune.ac.in}
\author{T S Mahesh}
\email{mahesh.ts@iiserpune.ac.in}

\affiliation{Department of Physics and NMR Research Center,\\
  Indian Institute of Science Education and Research, Pune 411008, India}

\begin{abstract}
 Discrete time crystals (DTC) lock an oscillation to a subharmonic of a periodic drive. We show that this temporal rigidity can stabilize the evolving phase of multiple-quantum coherences during interferometric ac-field sensing. In an NMR register of ten coupled spins, we compare the phase accumulated under an emulated alternating field with the central-spin interaction active or suppressed. In the interacting regime, the measured phase follows DTC evolution even in the presence of control imperfections and transverse noise. Higher-order coherences amplify the phase response to the target ac-field, but are also more susceptible to decoherence, giving rise to an optimal coherence order for practical sensing. In our settings, sixth-order coherence exhibited the largest DTC-stabilized sensing gain. Frequency scans revealed a lock-in resonance robust to drive errors, and four-spin simulations show that phase-sensitive detection persists under strong coupling disorder.
\end{abstract}

\keywords{}
\maketitle

\textit{Introduction.---}Discrete time crystals (DTCs) exhibit a collective response at a subharmonic of the drive frequency that remains locked even as the drive is perturbed \cite{else2016_floquettimecrystals}. This rigidity has motivated proposals to use periodically driven interacting systems for robust quantum sensing \cite{choi2017quantummetrologybasedstrongly,dooley2018robust,yousefjani2025_dtcsensing}, including many-body lock-in detection of oscillating fields \cite{zhuang2021_manybodylockin}. Experiments on spin ensembles have revealed signatures of discrete time-crystalline order in the presence of dissipation \cite{pal18_starsystemDTC,OSullivan_2020} and demonstrated frequency-selective sensing of magnetic fields \cite{moon2026sensing}. A central question for interferometric sensing is whether such rigidity extends to the relative phase of an entangled state as it evolves continuously in response to an external field.

Multiple-quantum (MQ) coherences offer a natural setting in which to address this question. A coherence between spin configurations with different longitudinal magnetizations acquires a relative phase under a common rotation, at a rate proportional to their magnetization difference. For $N$ spins, entanglement can reduce the ideal phase uncertainty from the standard quantum limit (SQL), $1/\sqrt{N}$, to the Heisenberg limit (HL), $1/N$, at fixed repetition number \cite{holland1993_interferometricdetection,bollinger1996_optimal,giovannetti2006_quantummetrology,giovannetti2011advances,pezz2018_quantummetrology}. Quantum-enhanced phase estimation has been demonstrated in optical interferometry and spectroscopy \cite{xiao1987_precisionmeasurement,leibfried2004_heisenbergspectroscopy,nagata2007_beatingSQL}, with near-Heisenberg scaling in excitation number \cite{wang2019heisenberg} and Heisenberg scaling in interrogation time \cite{liu2021experimental}. Other developments include many-body shadow metrology via Clifford lensing \cite{asthana2026efficient} and quantum lock-in sensing with entangled probes \cite{zhang2025entanglement}. Exploiting collective phase amplification under imperfect driving requires preserving the relative phase of these superpositions.

Central-spin registers with equivalent satellites offer independent access to MQ coherence orders \cite{Mahesh_2021_starreview}. In nuclear spin systems, this geometry has enabled the demonstration of enhanced field-induced phase accumulation \cite{jones2009_10spins} and rigid period doubling under periodic driving \cite{pal18_starsystemDTC}. Theoretical studies have identified mechanisms for subharmonic dynamics in a variety of central-spin models \cite{frantzeskakis2023_centralspinheisen,kumar2025_fragmentation,biswas2026_floquet}. Time-crystalline dynamics of Greenberger-Horne-Zeilinger (GHZ) superpositions have also been demonstrated in superconducting-qubit arrays \cite{bao2024creating}.

Here we realize rigid subharmonic dynamics of MQ coherences in a ten-spin register and refer to them as entangled time crystals (ETCs). Applying $\pi$ pulses to the central spin between successive collective $\pi$ pulses dynamically suppresses the interaction, allowing us to compare driven evolution with the interaction present (ETC on) and effectively absent (ETC off). 
By monitoring the phase of the MQ coherence undergoing ETC on or off evolution, we find that the interaction stabilizes the accumulated signal phase over a wider range of interrogation times in the presence of control imperfections and transverse noise.
At high coherence orders, the increased rate of phase accumulation competes with a greater susceptibility to decoherence \cite{khurana2016spectral,alexander2026quantum}. We resolve this competition experimentally by comparing coherence orders, interrogation times, and noise conditions in the same register.
Finally, simulations of a four-spin system establish the robustness of the sensing response against substantial disorder in the spin-spin couplings.

\begin{figure}
  \centering
  \includegraphics[trim=2cm 1.5cm 2cm 1cm,clip=,width=\linewidth]{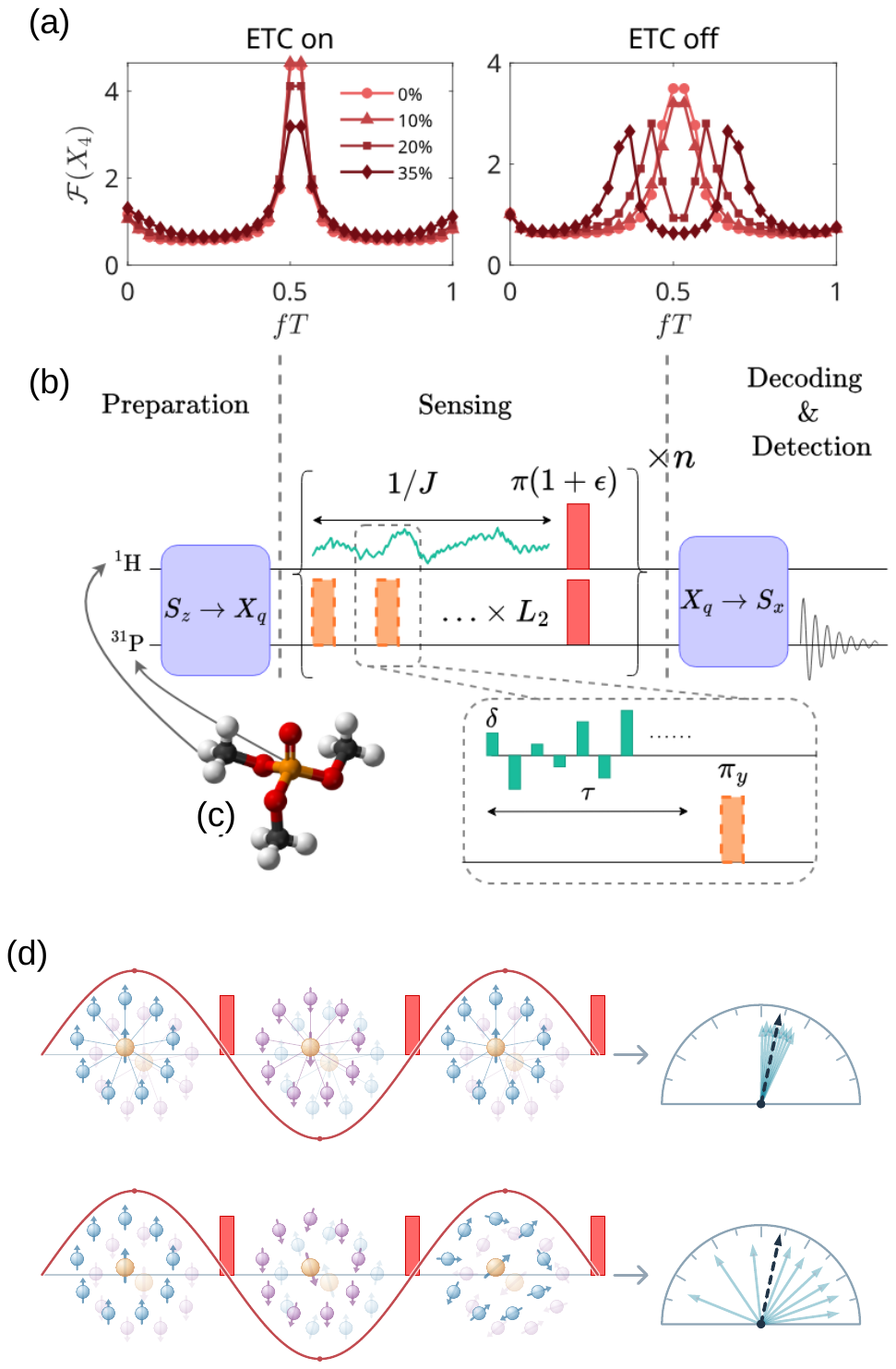}
  \caption{(a) Fourier spectra of $X_4$ with ETC on and off for several fractional kick-angle errors $\epsilon$, obtained from time traces in which the kick number $n$ ranges from 0 to 30. (b) Preparation, sensing, and readout sequence. Refocusing pulses (dashed rectangles) on the central spin suppress $H_J$ with $L_2=30$ repetitions per drive period. Randomized weak rotations of the satellites implement transverse noise of strength $\kappa$. (c) Molecular structure of TMP with central $^{31}$P spin and nine $^1$H satellite spins. The coupling and drive period are $J=11.0$ Hz and $T=1/J$, respectively. (d) Schematic illustration of phase accumulation and readout with ETC on (upper trace) and off (lower trace).
    \label{fig:pulseprog} }
\end{figure}

\textit{Model and experimental realization.---}Our model is a periodically driven star of ten spins, comprising one central spin and nine equivalent satellites. We realize this model in trimethyl phosphite using liquid-state NMR at room temperature on a 400-MHz Bruker spectrometer [Fig.~\ref{fig:pulseprog}]. The central $^{31}$P spin has components $S^\mu$, and the nine $^1$H satellite spins have collective components $I^\mu=\sum_{j=1}^9 I_j^\mu$. In the rotating frame, with $\hbar=1$, the spins evolve under the Ising interaction
$H_J=2\pi J S^z I^z$, with coupling constant $J=11.0$ Hz.

For an $N$-spin star, take the spin configuration $|a_q\rangle=|0\rangle^{\otimes k_q}|1\rangle^{\otimes(N-k_q)}$, where $k_q=(N+q)/2$, $|0\rangle$ denotes spin up, and the first spin is the central spin. The configuration with all spins reversed is $|\bar a_q\rangle$. We construct the coherence between these configurations, symmetrized over the satellite spins. This is the many-some, some-many (MSSM) coherence of order $q$ \cite{Mahesh_2021_starreview},
\begin{equation}
C_q=\frac{i}{(N-1)!}\sum_{P}P|a_q\rangle\langle\bar a_q|P^\dagger ,
\label{eqn:mssmcoherence}
\end{equation}
where $P$ runs over all permutations of the satellite spins. Each pair of configurations differs in total longitudinal magnetization by $q$ but is degenerate under the Ising interaction. Consequently, $[S^z+I^z,C_q]=qC_q$ and $[H_J,C_q]=0$. In the limit $q=N$, the operator reduces to the NOON state, the coherence between the two fully polarized configurations.

Writing $C_q=X_q+iY_q$ in terms of Hermitian quadratures $X_q$ and $Y_q$, we prepare the initial state $\rho_q(0)=\mathbf{1}/2^N+\varepsilon X_q$ from thermal equilibrium \cite{Mahesh_2021_starreview}. The polarization $\varepsilon\sim10^{-5}$ sets the weight of the cat-state coherences in the deviation from the maximally mixed state. We probe the dynamics of these coherences, which are isomorphic to entangled states within the paradigm of pseudopure states \cite{cory1998nuclear}.

The periodic drive consists of free evolution for $T=1/J$ followed by a collective rotation about a transverse axis. The Floquet operator is
\begin{equation}
U_F=R_y[\pi(1+\epsilon)]e^{-iH_JT},\quad
R_\mu(\theta)=e^{-i\theta(S^\mu+I^\mu)} .
\label{eqn:Unitarydefn}
\end{equation}
Here $\epsilon$ denotes the fractional deviation from an ideal spin flip.
For our nine-satellite register, conjugation by $e^{-iH_JT}$ reverses the collective transverse spin. The $H_J$ interaction refocuses kick errors over successive drive periods \cite{pal18_starsystemDTC,biswas2026_floquet}, which underlies the experimentally observed rigidity. With ETC on, the spectrum of $X_4$ remains peaked near $fT=1/2$ for fractional kick-angle errors as large as $35\%$ [Fig.~\ref{fig:pulseprog}(a)]. With ETC off, the peak splits for errors exceeding $10\%$, indicating the loss of subharmonic locking.

\textit{Interferometric sensing protocol.---}
We probe the response to an emulated longitudinal field $H_{\rm ac}(t)=\widehat\Omega\sin(\omega t)(S^z+I^z)$, with amplitude $\widehat\Omega$ to be estimated. Because $H_{\rm ac}(t)$ commutes with $H_J$, the effect of the field between control pulses is a collective rotation about $z$. We emulate the field by shifting the phases of the control pulses and accounting for the net frame rotation at readout. The accumulated rotation angle is $\widehat\Omega\int_0^t\sin(\omega t')\,dt'$, and the same angle is imposed on both nuclear species.

After $n$ drive periods, we select the desired MQ coherence and map it to a coherence of the central spin for readout [Fig.~\ref{fig:pulseprog}(b)] \cite{Mahesh_2021_starreview}. The measured complex signal is proportional to
\begin{equation}
s_q(n)=\operatorname{Tr}[C_q\rho_q(nT)]
=\langle X_q\rangle_n+i\langle Y_q\rangle_n .
\label{eqn:mqsignal}
\end{equation}
For even $N$, an ideal $\pi_y$ kick transforms $C_q$ into $-C_q^\dagger$, reversing the sign of $X_q$ and leaving $Y_q$ invariant. This transformation reflects the phase on alternate kicks. Subtracting the initial phase and accounting for the reflection yields the rectified phase
\begin{gather}
\widehat\phi_q(n)=(-1)^n(\arg[s_q(n)]-\arg[s_q(0)])
\nonumber \\
+\frac{\pi}{2}[1-(-1)^n]\mod{2\pi}.
\label{eqn:Phi2phi}
\end{gather}

\begin{figure*}
  \centering
  \includegraphics[clip=,width=0.9\linewidth]{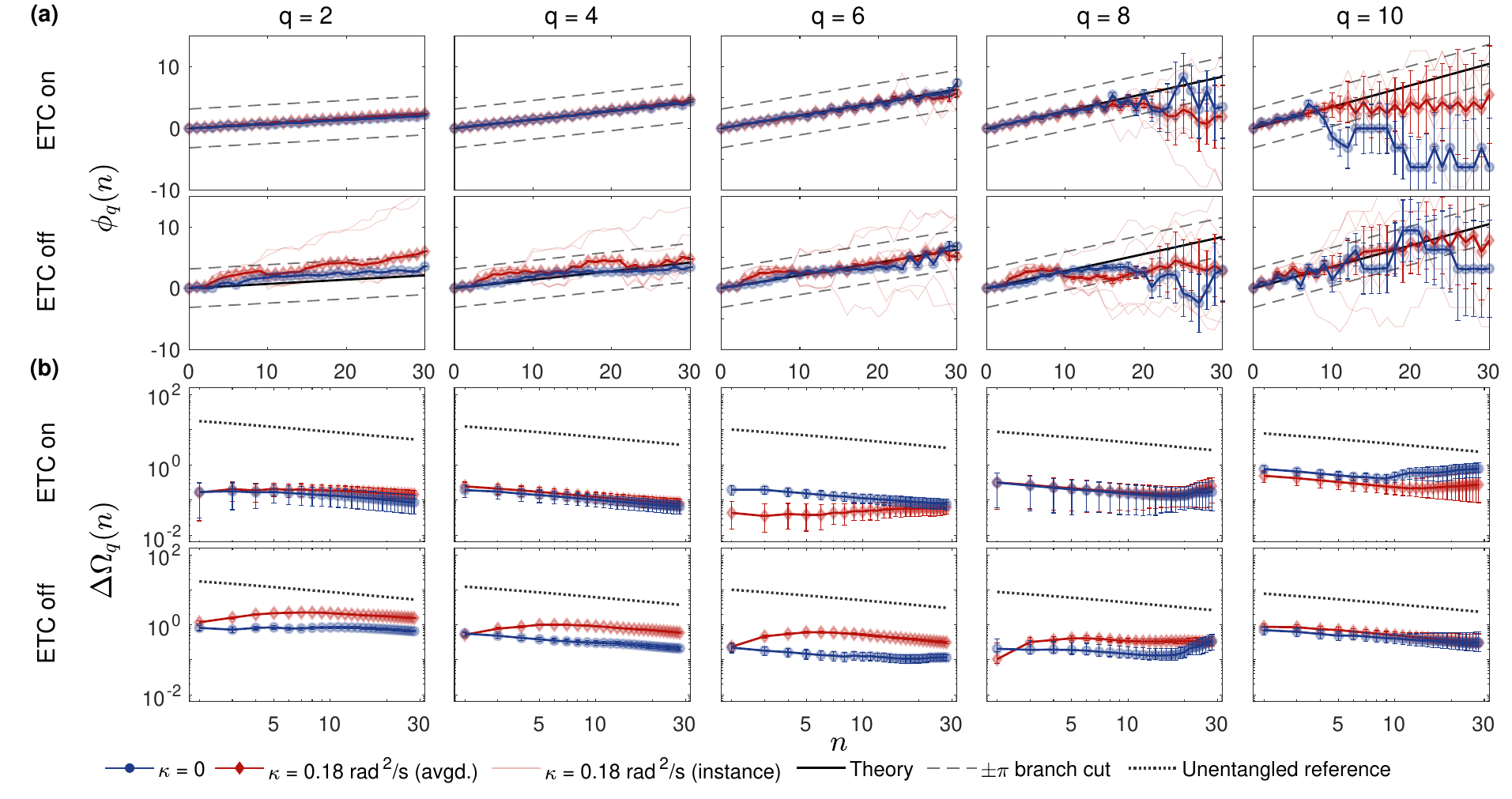}
  \caption{(a) Unwrapped phase trajectories for several coherence orders with ETC on and off with only intrinsic pulse errors ($\epsilon=0$) for a resonant field amplitude of $\widehat\Omega = 0.6$ rad/s, in the absence or presence of added noise ($\kappa$). For the noisy case, the phases are averaged over eight realizations of added transverse noise ($\kappa=0.18$ rad$^2$/s), with the individual realizations shown as faint curves. Solid black lines denote the ideal phase accumulation, and dashed lines denote offsets of $\pm \pi$ about it. (b) Cumulative root-mean-square (rms) deviation $\Delta \Omega_q(n)$ between the estimated field amplitude $\Omega_q(n)$ and the reference amplitude $\widehat\Omega$.
  Dotted lines show the random-phase reference $\Delta \Omega_q(n)$ for independent single-spin estimates with phases uniformly distributed in $[0,2\pi)$, averaged over as many spins as the coherence order. Phase error bars in (a) represent standard deviations from repeated measurements. The bounds in (b) are obtained by evaluating the cumulative error at the corresponding lower and upper bounds on the magnitude of the phase deviations. The results with applied kick-angle errors are in Appendix \ref{app:eps20data}
    \label{fig:acsensingmain} }
\end{figure*}

The spin flips also reverse the sign of the sensing Hamiltonian in the toggling frame. In ideal conditions the phase accumulates as
\begin{equation}
\widehat{\phi}_q(n)=q\widehat{\Omega}\int_0^{nT}(-1)^{\lfloor t/T\rfloor}\sin(\omega t)\,dt .
\label{eqn:acfilter}
\end{equation}
At the fundamental resonance, $\omega=\pi/T$, the kicks coincide with the zero crossings of the field. The sign reversal at each kick makes the contributions from successive half cycles add constructively \cite{choi2017quantummetrologybasedstrongly,zhuang2021_manybodylockin}, yielding
\begin{equation}
\widehat\phi_q(n)=2qn\widehat\Omega T/\pi.
\label{eqn:resonantphase}
\end{equation}
The resonant field thus generates a phase that grows linearly with interrogation time, with a slope proportional to $q$. This collective amplification offers a route toward HL if the coherence can be prepared, maintained, and read out with sufficient fidelity.

\textit{Resonant phase accumulation.---}
We now discuss the experimental results.
Fig.~\ref{fig:acsensingmain}(a) shows the experimentally obtained phase trajectories for a resonant field as a function of kick number $n$, with and without added $x$ noise. Spatial variations in the control field and instrumental imperfections introduce residual errors even in the absence of a programmed kick-angle error.
To study their interplay with transverse fluctuations, we implement $x$ noise of strength $\kappa$ through random-angle rotations of the satellite spins during the interaction intervals generated by $H_J$.
At noise strength $\kappa = 0.18$ rad$^2$/s, we average the measured phase trajectories over eight independent realizations of the transverse noise.
With ETC on, the trajectories for several coherence orders remain close to the ideal linear ramp over a substantially longer interval, even under added noise. The deviations at the highest orders reveal increasing decoherence \cite{khurana2016spectral,alexander2026quantum} and associated errors.

To quantify the accuracy of the field estimates, we compare the sequence of inferred amplitudes $\Omega_q(n)$ with the prescribed amplitude $\widehat\Omega$ using the cumulative root-mean-square deviation
\begin{gather}
\Delta\Omega_q(n) =\dfrac{\pi}{2qT}\sqrt{\dfrac{1}{n}\sum_{k=1}^{n}\left(\frac{\phi_{q}(k)-\widehat\phi_q(k)}{k}\right)^2}.
\end{gather}
Fig.~\ref{fig:acsensingmain}(b) shows $\Delta\Omega_q(n)$ as a function of kick number $n$ for each coherence order $q$ and with or without transverse noise of strength $\kappa$.
For several coherence orders, $\Delta\Omega_q(n)$ remains well below the independent-spin random-phase reference (dotted lines) over an extended range of interrogation times [Fig.~\ref{fig:acsensingmain}(b)]. For intermediate coherence orders, the interaction substantially prolongs this regime of accurate field estimation. Compared to ETC off, ETC on curves are substatially lower in error scales, except at $q=10$, where decoherence has a dominating effect.

\begin{figure}
  \centering
  \includegraphics[trim= {0cm 0cm 0.0cm 0cm} , clip,width=.85\linewidth]{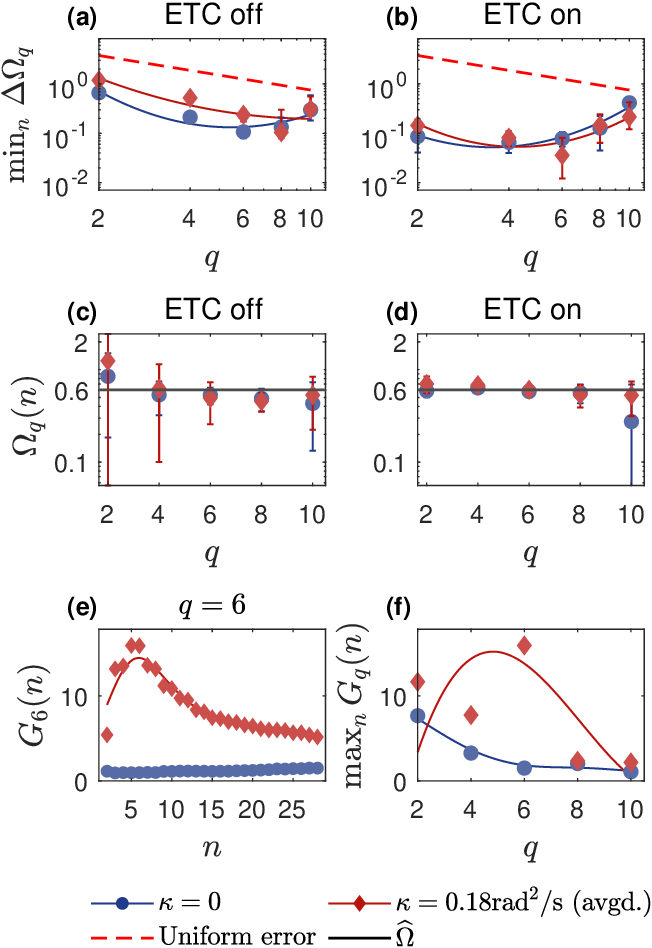}

  \caption{(a),(b) Minimum cumulative error $\Delta\Omega_q$ over $n$ and (c),(d) estimated field amplitude $\Omega_q(n)$ at the minimizing kick number, for the coherence orders $q$. Left and right columns correspond to ETC off and on, respectively. Blue circles show the results in the presence of intrinsic noise, and red diamonds show the results with added transverse noise. In (a),(b), the dashed curves give the reference for uniformly distributed phases in $[0,2\pi)$. In (c),(d), the horizontal line denotes the prescribed field amplitude and the bars indicate the minimum cumulative error. (e) Sensing gain $G_6(n)$ versus $n$. (f) Maximum sensing gain $G_q$ over $n$ versus $q$. Smooth curves serve as guides to the eye. \label{fig:optrateandgain} }
\end{figure}

\textit{Optimal coherence order.---}We examine the dependence of the sensing error on coherence order $q$ in Figs.~\ref{fig:optrateandgain}(a, b), which show the minimum of $\Delta\Omega_q(n)$ over the measured kick numbers $n$ for each $q$, with ETC off and on, respectively.
For a fixed phase uncertainty and interrogation time, the collective phase response implies an amplitude error inversely proportional to $q$, as illustrated by the scaling of the uniform-phase reference.
Experimentally, the error initially decreases as $q$ increases. At higher $q$, the faster decay of coherence and increased sensitivity to control imperfections outweigh the larger phase response, giving rise to an optimum at intermediate coherence order.
Figs.~\ref{fig:optrateandgain}(c, d) show the estimated amplitude $\Omega_q(n)$ evaluated at the kick number that minimizes the cumulative error, with ETC off and on, respectively. The horizontal line denotes the prescribed field amplitude $\widehat{\Omega} = 0.6$ rad/s. The most accurate estimates are generally obtained at the intermediate orders $q=4, ~6, ~8$.
Fig.~\ref{fig:optrateandgain}(e) shows the interaction-induced sensing gain $G_6(n)$, defined as the ratio of $\Delta\Omega_6(n)$ with ETC off to that with ETC on, as a function of $n$. The gain is considerably larger in the presence of added noise and reaches its maximum near $n=5$. Fig.~\ref{fig:optrateandgain}(f) shows the maximum value of $G_q(n)$ over the measured kick numbers $n$ for each $q$. Without added noise, the gain generally decreases with $q$. With added noise, the gain is largest at $q=6$.

\begin{figure}
  \centering
  \includegraphics[trim= {0cm 0cm 0.0cm 0cm} , clip,width=0.85\linewidth]{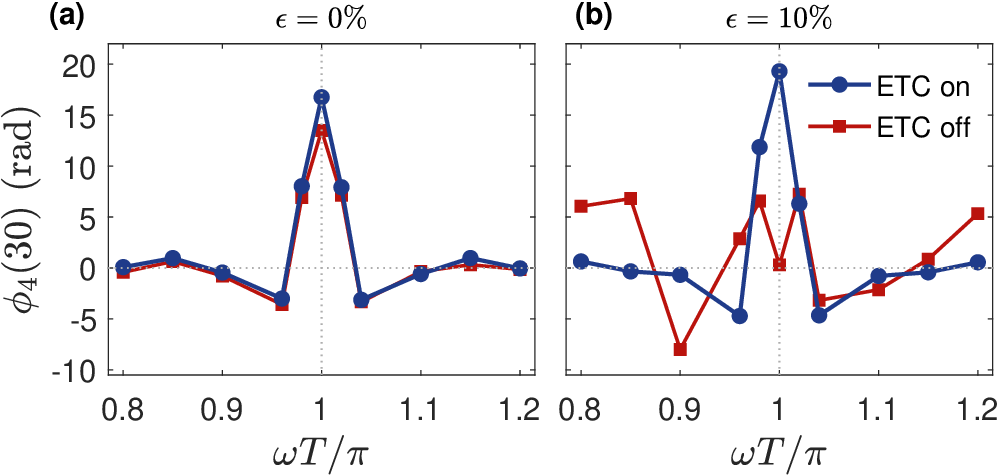}
  \caption{Accumulated phase $\phi_4(30)$ as a function of ac-field frequency $\omega$ for ETC on and off, in the absence (a) and presence (b) of a systematic kick-angle error. \label{fig:offreso} }
\end{figure}

\textit{Frequency selectivity.---}In the vicinity of the fundamental lock-in resonance, detuning the signal from the subharmonic frequency of the drive leads to partial cancellation of the phase contributions from successive periods. The finite interrogation time determines the width of the ideal response.
Fig.~\ref{fig:offreso} shows the measured accumulated phase for $q=4$ as a function of field frequency in units of the resonant frequency $\pi/T$, for two values of the systematic kick-angle error $\epsilon$.
With ETC on, the resonance remains clearly resolved in the presence of control errors, and the accumulated phase falls sharply at a frequency offset of $5\%$. With ETC off, the central resonance is strongly suppressed for a kick-angle error of $\epsilon = 10$\%.
 
\begin{figure}
  \centering
  \includegraphics[trim= {0cm 0cm 0.0cm 0cm} , clip,width=0.8\linewidth]{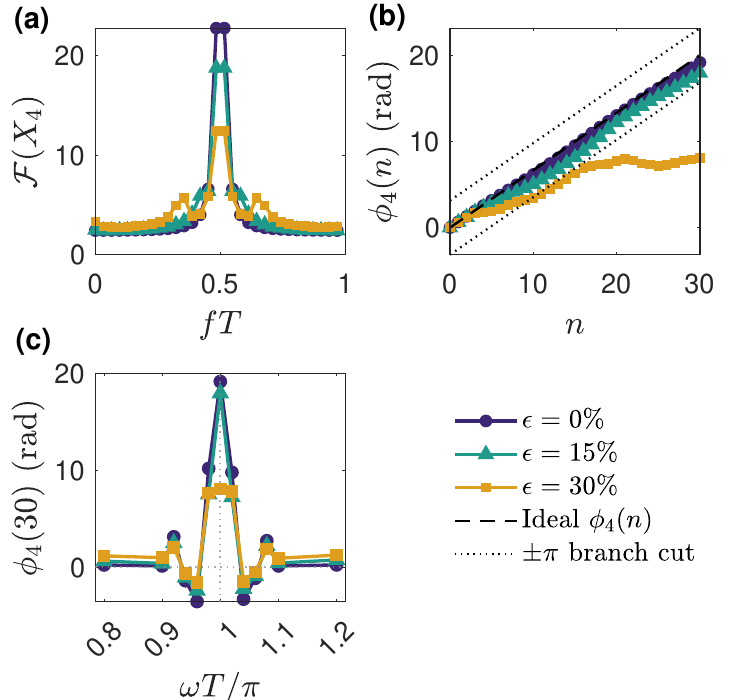}
  \caption{Simulated dynamics of a central spin coupled to three satellites with disordered interaction strengths, for several fractional kick-angle errors. (a) Fourier spectrum revealing the rigidity of the subharmonic oscillations of $X_4$. (b) Resonant phase $\phi_4(n)$ as a function of kick number $n$ for field amplitude $\Omega = \pi J/12$. (c) Frequency dependence of the final accumulated phase $\phi_4(30)$. \label{fig:disorder} }
\end{figure}

\textit{Robustness to coupling disorder.---}To test the applicability of the sensing protocol to systems with inequivalent couplings, we numerically simulate the dynamics of a central spin coupled to three satellite spins. We average the readout over 128 independent disorder realizations. For each realization, the full density matrix evolves according to the master equation
\begin{align}
  \dot{\rho} = -i[H(t)+ 2\pi S^z\sum_{m=1}^3J_m I_m^z, \rho] -\dfrac{\kappa}{2}[I^x,[I^x,\rho]].
\end{align}
The double commutator models collective transverse noise acting on the satellite spins. In each realization, the couplings $J_m$ are drawn independently from a Gaussian distribution with mean $J=11$ Hz, comparable to the experimental coupling, and standard deviation $\sigma = J$. The simulated dynamics and frequency response are shown in Fig.~\ref{fig:disorder}.
Even for a spread $\sigma$ comparable to the mean coupling, the subharmonic peak remains well defined, and the phase accumulates nearly linearly for small and moderate kick-angle errors. Larger errors substantially reduce the phase accumulation and resonant response.

\textit{Conclusions.---}
Our experiments establish that the temporal rigidity of multiple-quantum time crystals can stabilize a continuously evolving interferometric phase. In a driven central-spin register, the interaction that locks the subharmonic oscillations also improves field estimation in the presence of control errors and transverse noise. The competing effects of collective phase amplification and loss of coherence set a optimal coherence order that depends on the noise and decoherence mechanisms of the probe. The persistence of the resonant response in simulations with substantial coupling disorder suggests a broader applicability to central-spin architectures. These results provide a route toward robust interferometric sensing with quantum-correlated probes, in which time-crystalline dynamics could help realize sensitivity beyond the standard quantum limit.

\textit{Acknowledgments.---}
We thank Dr. Sandeep Mishra and Mr. Nitin Dalvi for their assistance. We acknowledge financial support from the Department of Science and Technology, Government of India, through the National Mission on Interdisciplinary Cyber-Physical Systems and the I-HUB Quantum Technology Foundation, IISER Pune. The authors acknowledge the use of ChatGPT (OpenAI) to assist with language refinement, grammatical corrections, and improving the overall readability of the manuscript.

\bibliography{bibliography}

\section*{End Matter}
\appendix
\setcounter{secnumdepth}{1}

\section{Results for finite applied kick-angle errors}
\label{app:eps20data}

\begin{figure*}
  \centering
  \includegraphics[clip=,width=0.9\linewidth]{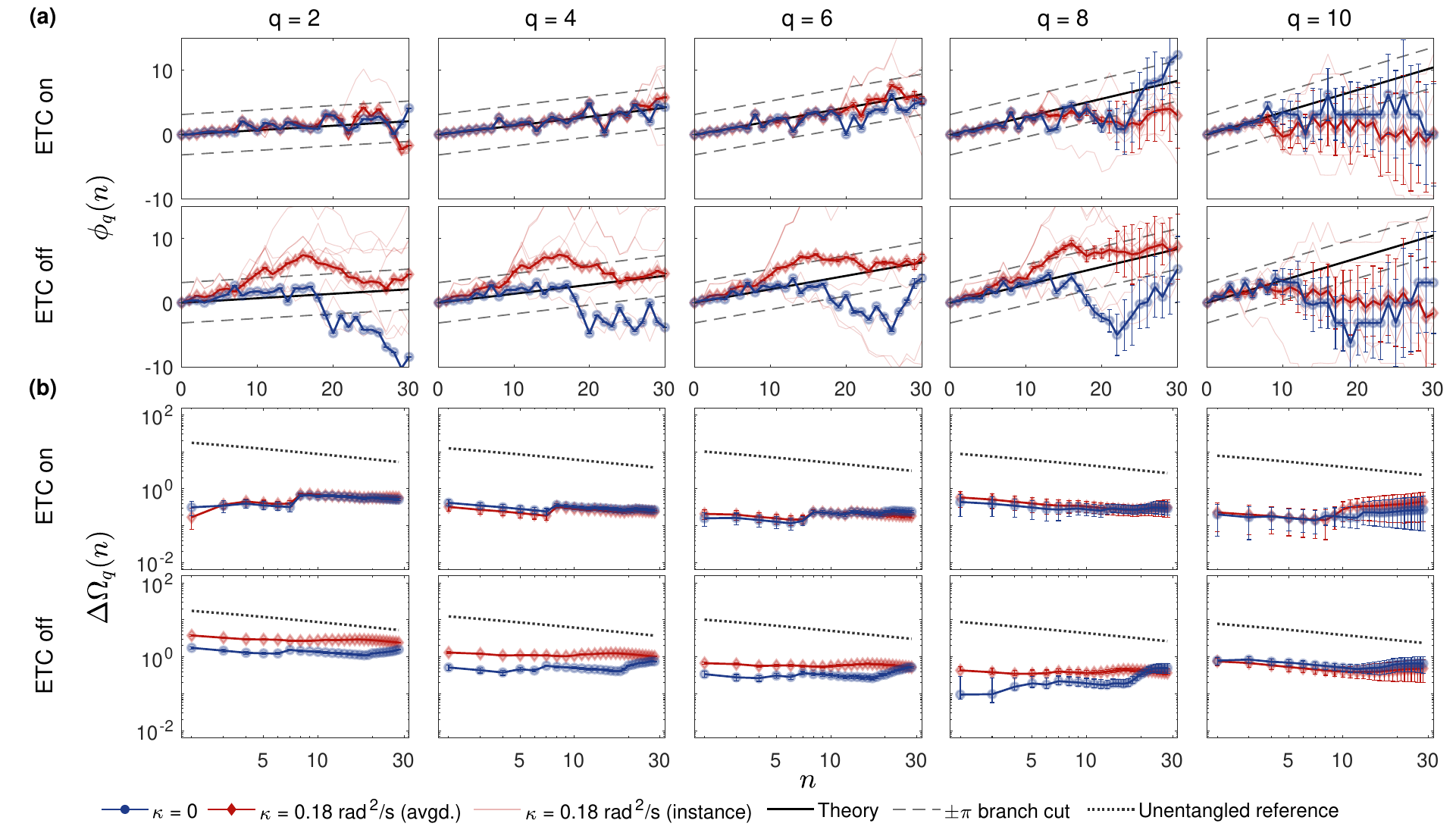}
  \caption{Plots of the unwrapped phase trajectories (a) and cumulative rms deviation (b) for kick-angle error $\epsilon=20\%$. All other parameters are the same as Fig. \ref{fig:acsensingmain}. We notice the deviation from the theoretical phase is larger than in the $\epsilon=0$ case, but ETC stabilization is still present and significant.
    \label{fig:acsensing20eps} }
\end{figure*}

\end{document}